\documentclass[12pt]{article}

\usepackage{graphics}
\usepackage{amsthm}
\usepackage{amssymb}
\usepackage{amsmath}
\usepackage{amsfonts}
\usepackage{epic}
\usepackage{hyperref}
\usepackage{epsfig}
\usepackage{bm}
\usepackage{amscd}
\usepackage[T1]{fontenc}
\usepackage[utf8]{inputenc}
\usepackage[margin=1in]{geometry}
\usepackage{amsmath,amssymb}
\usepackage[right,mathlines]{lineno}
\newcommand{\dd}{\mathrm{d}}

\theoremstyle{plain}

\theoremstyle{definition}

\def\be{\begin{equation}}
\def\ee{\end{equation}}
\smallskip

\begin{document}

\headsep=-0.5cm

\begin{titlepage}
\begin{flushright}
\end{flushright}
\begin{center}
\noindent{{\LARGE{On self-gravitating Yang monopoles in higher dimensions}}}

\smallskip
\smallskip
\smallskip

\smallskip
\smallskip

\smallskip

\smallskip

\smallskip
\smallskip
\noindent{\large{Gaston Giribet$^{1}$, Jaewoo Lee$^{1}$, Julio Oliva$^2$, Marcelo Oyarzo$^3$}}
\end{center}

\smallskip
\smallskip
\smallskip
\smallskip

\centerline{$^1$Center for Cosmology and Particle Physics, Department of Physics, New York University}
\centerline{{\it 726 Broadway, New York, NY10003, USA.}}

\smallskip
\smallskip
\smallskip
\smallskip

\centerline{$^2$ Departamento de F\'{\i}sica, Universidad de Concepci\'on}
\centerline{{\it Casilla 160-C, Concepci\'on, Chile.}}

\smallskip
\smallskip
\smallskip
\smallskip

\centerline{$^3$ Departamento de F\'{\i}sica de Part\'{\i}culas \& Instituto Galego de F\'{\i}sica de Altas Enerx\'{\i}as}
\centerline{{\it Universidade de Santiago de Compostela, E-15782 Santiago de Compostela, Spain.}}

\smallskip
\smallskip

\smallskip
\smallskip

\smallskip

\smallskip
\smallskip

\smallskip

\smallskip
\begin{abstract}
The Yang monopole is a static, spherically symmetric solution to the $SU(2)$ Yang–Mills (YM) field equations in $5+1$ spacetime dimensions, thus providing a natural non-Abelian, higher-dimensional generalization of the Dirac magnetic monopole. Unlike its Abelian counterpart, however, the Yang monopole exhibits an infrared divergence: its energy grows linearly with distance, resulting in an infinite mass solution when coupled to Einstein gravity. The same feature is shared by some, but not all, of its higher-dimensional generalizations, and understanding this distinction is precisely the issue we address in this paper. We consider a setup in $9+1$ dimensions in which YM theory is coupled to gravity with quadratic and quartic curvature corrections, and higher-form fields similar to those appearing in string theory. We show that such a model admits self-gravitating solutions describing (black) Yang monopoles with finite mass.  This is made possible by the screening of the gravitational backreaction due to the higher-curvature contributions. The key is that the asymptotic behavior of the higher-curvature contributions depends not only on the energy density but also on the topology and conformal properties of the base manifold. Therefore, by placing the Yang monopole on a cone over a suitably chosen $8$-dimensional surface, it is possible to obtain a self-gravitating solution of finite mass.

\end{abstract}

\end{titlepage}

\newpage

 \section{Introduction}

The Yang monopole \cite{Yang} is a static, spherically symmetric solution to the $SU(2)$ Yang-Mills (YM) field equations in $5+1$ spacetime dimensions, thus providing a natural generalization of the Dirac magnetic monopole. It represents a point-like object in $\mathbb{R}^5\backslash \{0\}$, exhibiting $SO(5)\times \mathbb{R}$ symmetry, modulo gauge transformation. However, unlike its Abelian counterpart, the Yang monopole exhibits an infrared (IR) divergence: its energy grows linearly at large distance and, when coupled to Einstein gravity, yields an infinite mass. The same feature is shared by some, but not all, of its higher-dimensional generalizations \cite{GibbonsTownsend, Tchrakian, Kihara}. 

In $D=5+1$ dimensions, the Yang monopole is characterized by the flux of the 4-form $\text{Tr} \, F\wedge F$ across the 4-dimensional spheres that enclose the origin. In other words, the gauge field defines an $SU(2)$ bundle over $S^4$, and the monopole charge of the solution is given by its second Chern number,
\begin{equation}
    \frac{1}{8\pi^2}\int_{S^4} \text{Tr} \, F\wedge F\, = \, \pm 1,\label{Chern}
\end{equation}

The gauge configuration is singular on one hemisphere and regular on the other, so two patches are required. The transition function between patches is a map from the equatorial $S^3$ into $SU(2)$, with winding number $\pm 1$ in $\pi_3(SU(2))=\mathbb{Z}$, which gives the monopole charge. The $SO(5)$-symmetric solution has two possible values of the magnetic charge, given by the sign in (\ref{Chern}).

The Yang monopole field can be regarded as the canonical $SU(2)$ connection on the Hopf bundle over $S^4$. It can also be identified with the Belavin-Polyakov-Schwartz-Tyupkin Euclidean instanton solution on $\mathbb{R}^4$ conformally compactified onto $S^4$ \cite{BPST, BPST2}. 

Yang monopoles and their generalizations have been investigated in the context of the higher-dimensional Hall effect \cite{Hall, Hall2, Hall3}, heterotic string theory \cite{Polchinski}, and brane constructions \cite{Bergshoeff}. Nevertheless, as noted by Gibbons and Townsend, this solution has received relatively little attention in high-energy physics, presumably because of its pathological behavior in the IR. In asymptotically maximally symmetric spacetimes, the magnetic energy of the Yang monopole grows linearly with distance; consequently, when the gravitational backreaction is taken into account, the solution acquires an infinite Arnowitt-Deser-Misner (ADM) mass. This manifests itself through terms in the metric that decay very slowly with distance and eventually dominate the Newtonian potential. This conclusion, however, depends on the definition of gravitational energy: it was shown in \cite{Tekin} that an appropriate background-subtracted definition of conserved charges yields a finite mass for the gravitating monopole. See also \cite{GibbonsTownsend} for a discussion of the infrared divergence of the non-backreacting solution.

In this work, we approach the problem of the infinite gravitational energy of the backreacting Yang monopole from a different perspective. Specifically, we examine $SO(8)$ YM theory coupled to gravity in $9+1$ dimensions, including quadratic and quartic terms constructed from the Riemann tensor, as well as higher-form gauge fields similar to those appearing in string theory. For such a model, we demonstrate the existence of solutions containing a Yang monopole that do not exhibit the typical IR divergence. This is possible because the gravitational backreaction of the monopole energy can be compensated by a purely gravitational effect arising from the presence of the higher-curvature terms. For this to occur, the space in which the monopole resides must have specific geometric properties. In $9+1$ dimensions, we consider spaces that are cones over an $8$-dimensional manifold $\Sigma_8$ with the following properties: $\Sigma_8$ is a compact, non-conformally flat Einstein space having a natural $4$-sphere on which the monopole is to be defined. Under these conditions, the quadratic curvature terms give rise to slowly decaying contributions, governed by the conformal properties of the base manifold. For certain values of the coupling, these contributions can screen the gravitational backreaction of the monopole, rendering the resulting gravitational solution free of the IR divergence.

A natural candidate for $\Sigma_8$ is the product of two 4-spheres, $S^4 \times S^4= SO(5)/SO(4)\times SO(5)/SO(4)$. Other candidates exist, such as the quaternionic projective plane $Sp(3)/(Sp(2)\times Sp(1))$ and the oriented Grassmannian ${SO(6)}/({SO(4)\times SO(2)})$, along with more sophisticated examples. However, the choice $\Sigma_8 = S^4\times S^4$ will suffice to illustrate the mechanism. 

We construct static solutions in ($9+1$) dimensions with 21 Killing vectors generating the isometry group $\mathbb{R}\times SO(5)\times SO(5)$. The (massless) background geometry will be
\begin{equation}
    \text{d}s^2_0\,=\,-\text{d}\hat t^2+\text{d}\hat r^2+\frac{3}{7}\, \hat r^2\, \tilde{h}_{AB}\,\text{d}x^A\text{d}x^B \ , \ \ \ \ \ \tilde{h}_{AB}\,\text{d}x^A\text{d}x^B=\text{d}\Omega_4^2+\text{d}\bar{\Omega}_4^2 \label{tre}
\end{equation}
with $A,B=2,3,\dots,9$, and $\tilde h_{AB}$ is the metric on $\Sigma_8$ corresponding to the direct product of two unit 4-spheres. $\hat t\in \mathbb{R}$ and $\hat r\in \mathbb{R}_+$. The spacetime is Ricci-flat and exhibits a curvature singularity, with the Kretschmann scalar being $R_{\mu\nu\alpha\beta}R^{\mu\nu\alpha\beta}={448}/({3r^4})$. At large distance, the components of the Riemann tensor go like $O(r^{-2})$. The prefactor $3/7$ in (\ref{tre}) is needed for the 10-dimensional space to be Einstein, and it corresponds to the quotient of the Ricci scalar of the $S^8$ and that of $S^4\times S^4$.

In this spacetime, we place a Yang monopole and consider its gravitational backreaction, including the effects of quadratic and quartic terms in the Riemann curvature. We will show that, for a specific choice of the coupling constants, the backreacting solution asymptotically approaches (\ref{tre}), , with a fall-off that yields a finite gravitational energy. In section 2, we introduce the field theory. In section 3, we propose the ansatz for the self-gravitating yang monopole. In section 4, we derive the solution and analyze its properties. Section 5 contains our conclusions. 

%
%
%
%
%
%
%
%
%
%
%
%
%
%
%
%
%

\section{The field theory}

In $D$ spacetime dimensions, let us consider the action
\begin{equation}
\begin{aligned}
I={}&\int\left(
\frac{c_0}{D} \text{R}^{(0)}
+\frac{c_1}{D-2} \text{R}^{(1)}
+\frac{c_2}{D-4} \text{R}^{(2)}
+\frac{c_4}{D-8} \text{R}^{(4)}
\right)+I_{\text{m}}
\end{aligned}
\label{eq:action}
\end{equation}
where $c_k$ are the coupling constants of the higher-curvature terms of Lovelock theory of gravity \cite{Lovelock}. For a $D$-dimensional vielbein 1-form $e^a=e^a_{\,\mu }\,dx^{\mu}$, with $\mu , a =0,1, 2, \dots, 9$,  we define the $k$-th Lovelock form by
\begin{equation}
\text{R}^{(k)}:=\epsilon_{a_1\cdots a_D}
R^{a_1a_2}\wedge\cdots\wedge R^{a_{2k-1}a_{2k}}
\wedge e^{a_{2k+1}}\wedge\cdots\wedge e^{a_D},
\qquad k=0,1,2,4.
\label{eq:lovelock-form}
\end{equation}
where $R^{ab}=\frac 12 R^{ab}_{\, \, \mu\nu} \,dx^{\mu }\wedge dx^{\nu}$ is the Riemann curvature 2-form. $\text{R}^{(0)}$ and $\text{R}^{(1)}$ correspond to the cosmological term and the Einstein-Hilbert Lagrangian, respectively. $\text{R}^{(2)}$ is the Gauss-Bonnet quadratic term originally introduced by Lanczos \cite{Lanczos}, which is often studied in relation to the low energy effective action of bosonic string theory \cite{Zwiebach} and appears in some M-theory compactifications. The Lagrangian density $\text{R}^{(4)}$ is the higher-dimensional generalization of the integrand appearing in the Chern–Weil representation of the Euler characteristic in 8 dimensions. The variation of the $k$-th Lovelock form defines the vector valued ($D-1$)-forms
\begin{equation}
E_a^{(k)}:=\epsilon_{a b_1\cdots b_{D-1}}
R^{b_1b_2}\wedge\cdots\wedge R^{b_{2k-1}b_{2k}}
\wedge e^{b_{2k+1}}\wedge\cdots\wedge e^{b_{D-1}}.
\label{eq:lovelock-variation-form}
\end{equation}

The matter content is given by the action
\begin{equation}
\begin{aligned}
I_{\text{m}}=\int\dd^D x\,\sqrt{-g}\left(
-\frac{1}{4\gamma^2}\operatorname{Tr}(F_{\mu\nu}F^{\mu\nu})
+\frac{\lambda}{4}F^{(4)}_{\mu\nu\rho\sigma}F^{(4)\mu\nu\rho\sigma}
\right)\, +\, \dots
\end{aligned}
\label{eq:action}
\end{equation}
consisting of the YM field $F=\dd A+\mathrm{i}A\wedge A$ (whose components are $F_{\mu \nu }^{\text{a}}$) with coupling constant $\gamma$, and the 4-form field $F^{(4)}$ (whose components are $F_{\mu \nu \alpha\beta  }^{(4)}$) with coupling constant $\lambda$. Varying this action with respect to the metric gives the energy--momentum tensors, whose components read
\begin{align}
T_{\mu\nu}=-\frac{2}{\sqrt{|g|}}\frac{\delta I_{\mathrm m}}{\delta g^{\mu\nu}}=\frac{1}{\gamma^2}\operatorname{Tr}\left(
F_{\mu\rho}F_{\nu}{}^{\rho}
-\frac14g_{\mu\nu}F_{\rho\sigma}F^{\rho\sigma}\right)+\lambda\left(
\frac14g_{\mu\nu}F^{(4)}_{\rho\sigma\eta\tau}F^{(4)\rho\sigma\eta\tau}
-2F^{(4)}_{\mu\alpha\beta\gamma}F^{(4)}_{\nu}{}^{\alpha\beta\gamma}
\right)
\nonumber
\end{align}
We define the vector-valued 1-form associated with the energy-momentum tensor as $T_a= e_a{}^\mu e_b{}^\nu T_{\mu\nu}\,\star e^b$, which corresponds to $\delta_e I_{\mathrm m}=\int\delta e^a\wedge T_a$. The vielbein equations thus read
\begin{equation}
c_0\,E_a^{(0)}\,+\,c_1\,E_a^{(1)}\,+\,c_2E_a^{(2)}\,+\,c_4\,E_a^{(4)}\,+\,T_a\,=\,0.
\label{eq:vielbein-equations}
\end{equation}
The gauge field equations are
\begin{align}
\dd\star F+\mathrm{i}\left(A\wedge\star F-\star F\wedge A\right)=0\ \ ,\ \  \ \ 
\dd\star F^{(4)}=0.
\label{eq:four-form-field-equation}
\end{align}
Hereafter, $D=10$.

\section{Self-gravitating Yang monopole}

\subsection{Ansatz}

In $9+1$ dimensions, we consider the following deformation of the metric (\ref{tre})
\begin{equation}
\dd s^2=-f(r)\,\dd t^2+\frac{\dd r^2}{f(r)}+r^2\,\widetilde h_{AB}(x)\,\dd x^A\dd x^B.
\label{eq:metric}
\end{equation}
where $r=\sqrt{3/7}\,\hat r$ and $t=\sqrt{7/3}\,\hat t$. In the large $r$ limit, the metric approaches $f(r)\to 3/7$. Let $\widetilde e^A$ be an orthonormal coframe for $\widetilde h$, where $\widetilde h_{AB}(x)\,\dd x^A\dd x^B$ is the metric on $\Sigma_8$, with $A,B=2,3,\dots , 9$. We choose the vielbein $e^0={f}^{\frac 12}\,\dd t$, $ e^1=f^{-\frac 12}{\dd r}$, and $ e^A=r\widetilde e^A$.

We write the metric on the 4-sphere in terms of coordinates $n^i$, with $i=1, \ldots,4$, as follows
\begin{equation}
\dd \Omega _4^2=\left(\delta_{ij}+\frac{n_i n_j}{1-n\cdot n}\right)\dd n^i\dd n^j,
\qquad n\cdot n<1.
\label{eq:first-sphere-metric}
\end{equation}
An analogous expression holds for $\text{d}\bar{\Omega}_4^2$, with $n^{i}$ replaced by $\bar n^{i}$. We take the gauge group to be $SO(4)\times SO(4)\subset SO(8)$. The gauge 1-form potential is then given by the sum of the two Yang monopole connections
\begin{equation}
A=\frac{n^i\dd n^j}{1+\sqrt{1-n\cdot n}}\,\mathrm t_{ij}
+\frac{\bar n^i\dd \bar n^j}{1+\sqrt{1-\bar n \cdot \bar n }}\,\bar{\mathrm {t}}_{ij}.
\label{eq:double-yang-monopole}
\end{equation}
with $i,j$=1,...,4. The generators of the two $SO(4)$ factors, ${\mathrm {t}}_{ij}$ and $\bar{\mathrm {t}}_{ij}$, are normalized as follows
\begin{equation}
\operatorname{Tr}(\mathrm t_{ij}\mathrm t_{jk})=-\frac{\mathrm N}{2}\delta_{ik},
\qquad
\operatorname{Tr}(\bar{\mathrm t}_{pq}\bar{\mathrm t}_{qs})=-\frac{\bar{\mathrm N}}{2}\delta_{ps}.
\label{eq:double-yang-generator-normalization}
\end{equation}

Finally, we consider a 4-form field $F^{(4)}$ that is homogeneous on the base manifold: for $\Sigma_8=S^4\times S^4$, let $\varepsilon_4$ and $\bar \varepsilon_4$ denote the volume forms of the unwarped factors. We take the 4-form ansatz
\begin{equation}
F^{(4)}=Q\, \varepsilon_4+\bar Q\,\bar \varepsilon_4.
\label{eq:four-form-ansatz}
\end{equation}


\section{Field equations}

\subsection{Wheeler polynomial}

We now solve the gravitational field equations (\ref{eq:vielbein-equations}) for the above ansatz. For $\Sigma_8=S^4\times S^4$, the $0$-components of the different Lovelock terms take the form
\begin{align}
E^{(4)}_0&=1152\,e^1\wedge\varepsilon_8\,
\frac{\dd}{\dd r}\bigl[rP_4(f(r))\bigr],
& P_4(f)&=3-12f+42f^2-60f^3+35f^4,
\label{eq:summary-E0-quartic}\\
E^{(2)}_0&=576\,e^1\wedge\varepsilon_8\,
\frac{\dd}{\dd r}\bigl[r^5P_2(f(r))\bigr],
& P_2(f)&=14-60f+70f^2,
\label{eq:summary-E0-quadratic}\\
E^{(1)}_0&=40320\,e^1\wedge\varepsilon_8\,
\frac{\dd}{\dd r}\bigl[r^7P_1(f(r))\bigr],
& P_1(f)&=\frac37-f,
\label{eq:summary-E0-linear}\\
E^{(0)}_0&=362880\,r^8e^1\wedge \varepsilon_8.
\label{eq:summary-E0-zeroth}
\end{align}
with $\varepsilon_8$ being the unwarped base volume form. Large numerical coefficients such as those appearing in (\ref{eq:summary-E0-quartic})-(\ref{eq:summary-E0-zeroth}) are common in higher-dimensional gravity because they arise from combinatorial factors. For example, $40320=8!$, $362880 =9!$, etc.

The two $S^4$ factors are indistinguishable at the level of the metric. The corresponding equations can be subtracted. The matter contributions then imply $\mathrm N=\bar{\mathrm N}$ and $Q^2=\bar Q^2$.
This yields
\begin{equation}
    T_0 = e^1 \wedge \varepsilon_8 \,\Big(12 \lambda Q^2 - N {r^4}/{\gamma}\Big),
\end{equation}
which allows us to compute the gravitational field equations.

Before proceeding, we redefine the gravitational coupling constants as follows
\begin{equation}
\begin{aligned}
c_0=-\frac{\Lambda}{8\pi G\,9!}, \ \ \  \
c_1=\frac{1}{16\pi G\,7!}, \ \ \ \
c_2=\frac{\alpha}{16\pi G\,5!},\ \ \ \
c_4=\frac{\beta}{16\pi G},
\end{aligned}
\label{eq:summary-coupling-definitions}
\end{equation}
along with the rescaled gauge couplings
\begin{equation}
\begin{aligned}
\lambda=\frac{\widetilde{\lambda}}{16\pi G},
 \ \ \ \ \ \ {\gamma^2}&={16\pi G}{\widetilde{\gamma}^2}.
\end{aligned}
\label{eq:summary-coupling-definitions2}
\end{equation}

The so-called Wheeler polynomial is obtained by considering the $0$-component of the field equations \cite{Wheeler}. Substituting the corresponding Lovelock terms and matter source gives
\begin{equation}
\begin{aligned}
\mu_0={}&-\frac{2\Lambda}{9}r^9
+8r^7\left(\frac37-f(r)\right)
+\frac{24\alpha}{5}r^5\left(14-60f(r)+70f(r)^2\right)\\
&+1152\beta r\left(3-12f(r)+42f(r)^2-60f(r)^3+35f(r)^4\right)
-\frac{\mathrm N}{5\widetilde{\gamma}^2}r^5
+12\widetilde{\lambda}Q^2r.
\end{aligned}
\label{eq:mu0-wheeler-polynomial}
\end{equation}
where $\mu_0$ is an arbitrary constant, ultimately associated to the mass. In deriving (\ref{eq:mu0-wheeler-polynomial}) we have used that the Euler characteristic of $\Sigma_8=S^4\times S^4$ is $\chi_{(\Sigma_8)} =4$, with volume $\text{Vol}_{(\Sigma_8)}=64\pi^4/9$; the 8-dimensional Ricci scalar is $\tilde{R}=24$, and the Weyl tensor $\tilde C_{A\,\,CD}^{\,\,B}$ obeys $\tilde C_{ACDE}\tilde C^{BCDE}=({24}/{7})\delta^{B}_A$; see \cite{Dotti, Julio, Julio2, Charmousis}.

\subsection{$R^2$ terms}

To gain some intuition about the form of the solution, we first consider the case $\beta=0$ and $\alpha\ne0$. In this case, the metric function $f(r)$ reads
\begin{equation}
f(r)=\frac37+\frac{r^2}{84\alpha}\left(1- h(r)
\right)  
\label{eq:f-roots-beta-zero}
\end{equation}
with
\begin{equation}
h^2(r)={
1+\frac{14}{3}\alpha\Lambda
-\frac{576\alpha^2}{5r^4}
+\frac{21\alpha\mathrm N}{5\widetilde{\gamma}^2r^4}
-\frac{252\alpha\widetilde{\lambda}Q^2}{r^8}
+\frac{21\alpha\mu_0}{r^9}}
,
\label{eq:f-roots-beta-zero2}
\end{equation}
which, of course, tends to the solution of Einstein-YM equations in the limit $\alpha\to 0$. 

It is instructive to analyze this solution in the large-$r$ limit. The resulting expansion is
\begin{align}
f(r)\simeq
\frac{3}{7}
+\frac{1-\eta}{84\alpha}\,r^2
+\frac{\xi }{\eta}
\frac{1}{r^2}
+\frac{1}{2\eta }\left(
{3\widetilde{\lambda}Q^2}
+84 \frac{\alpha \xi ^2}{\eta^2}
\right)\frac{1}{r^6}-\frac{\mu_0}{8\eta}\frac{1}{r^7}
+O(r^{-10}).
\end{align}
where we have defined
\begin{equation}
 \eta^2 \,:=1\,+\frac{14}{3}\alpha\Lambda \ , \ \ \ \  \xi \,:=\,
\frac{24\alpha}{35}
-\frac{\mathrm N}{40\widetilde{\gamma}^2}
\end{equation}

If $\xi =0$ and $Q=0$ then both the terms $O(r^{-2})$ and $O(r^{-6})$ vanish. In that case, the 10-dimensional Newtonian term $O(r^{-7})$ is the leading contribution in the gravitational potential. For $Q\neq 0$, however, the term $O(r^{-6})$ persists even if $\xi =0$. In order to cancel such a term, the inclusion of quartic terms in the curvature is needed; see below.

Another useful way to analyze the solution (\ref{eq:f-roots-beta-zero2}) is to expand it in powers of $\alpha$; namely
\begin{align}
f(r)\simeq 
\frac37-\frac{r^2}{168}p_{(r)}
+\alpha\left(
\frac{r^2}{672}p_{(r)}^2
+\frac{24}{35r^2}
\right)
+\alpha^2\left(
-\frac{r^2}{1344}p_{(r)}^3
-\frac{12}{35r^2}p_{(r)}
\right)
+O(\alpha^3).
\end{align}
with the $\alpha$-independent polynomial
\begin{equation}
p_{(r)}\,:=\,
\frac{14}{3}\Lambda
+\frac{21\mathrm N}{5\widetilde{\gamma}^2r^4}
-\frac{252\widetilde{\lambda}Q^2}{r^8}
+\frac{21\mu_0}{r^9}.
\end{equation}
Combining the two expansions gives
\begin{align}
f(r)
\,\simeq\,\frac{3}{7}
+\frac{\xi }{r^2}
+\left( \frac32\widetilde{\lambda}Q^2 +\frac{21\alpha\mathrm N^2}{800\widetilde{\gamma}^{4}} \right)\frac1{r^6} -\frac{\mu_0}{8r^7} +O(r^{-10})+O(\alpha^2).\label{eq:f-roots-beta-zero2444}
\end{align}
where, in addition, we have set $\Lambda=0$. An consequence of (\ref{eq:f-roots-beta-zero2444}) is that the slowly decaying $O(r^{-2})$ term, which would otherwise dominate at large distances, vanishes when $\xi =0$. The latter condition relates terms of order $O(\alpha)$ to terms of order $O(\tilde{\gamma}^{-2})$. Determining the conditions under which the $O(r^{-6})$ term also vanishes therefore requires examining the terms of order $O(\alpha^2)$ in (\ref{eq:f-roots-beta-zero2444}). The next-to-leading $O(r^{-6})$ term persists, and eliminating it requires the inclusion of quartic curvature terms.

\subsection{$R^4$ terms}

For $\beta >0 $, the solution can be obtained explicitly, although solving the Wheeler polynomial is considerably more cumbersome. Using $\mathrm N=\bar{\mathrm N}$ and $Q^2=\bar Q^2$, the metric function takes the large-$r$ expansion
\begin{equation}
\begin{aligned}
f(r)\simeq {}&X\, r^2+\frac37+\frac{\xi_X }{\zeta_Xr^2}
+\frac{2304(6\beta)X}{49\zeta_Xr^4}
+\frac{1}{\zeta_X r^6}\Bigg(
\frac{1728720(6\beta)}{343}\frac{X^2\xi^2_X}{\zeta^2_X}
+\frac{56448(6\beta)}{343}\frac{X\xi_X}{\zeta_X}
\\
&\qquad+42\,\alpha\, \frac{\xi^2_X}{\zeta^2_X}
+\frac{16704(6\beta)}{343}+\frac 32\,\widetilde{\lambda}Q^2\Bigg)
-\frac{\mu_0}{8\zeta_Xr^7}+O(r^{-8}),
\end{aligned}
\label{eq:general-asymptotic-expansion}
\end{equation}
where we have defined
\begin{equation}
840(6\beta)X^4+42\alpha X^2-X-\frac{\Lambda}{36}=0.
\label{eq:general-X-equation}
\end{equation}
with
\begin{equation}
\zeta_X\,:=\,1-84\alpha X-3360(6\beta)X^3\ne0 \ , \ \ \ \ \ \xi_X\, :=\,\frac{576}{7}(6\beta)X^2+ \xi.
\label{eq:asymptotic-b2}
\end{equation}
Once again, large numerical factors appear as a result of combinatorial factors in $D=10$.

For $\beta =0$, we have $\xi_X=\xi$. For $\Lambda =0 $, which implies $X=0$ and thus $\zeta_X=1$, we have $\xi_0=\xi$ for arbitrary $\beta$. In the latter case, we get the expansion
\begin{equation}
\begin{aligned}
f(r)={}&\frac{3}{7}+\frac{\xi}{r^2}
+\Big({42\alpha \xi^2}+ \chi \Big)\frac{1}{r^6}
-\frac{\mu_0}{8\,r^7}
+O(r^{-8}).
\end{aligned}
\end{equation}
where we have defined
\begin{equation}
\chi \, :=\, \frac{2^7\,3^3\,29\,\beta }{7^3}
+\frac{3\widetilde{\lambda}Q^2}{2}
\end{equation}

Demanding $\xi=0$ and, in addition, the term $O(r^{-6})$ to vanish, we obtain the condition $\beta = -{343\,\tilde{\lambda} Q^2}/{22464}$. This corresponds to $\xi = \chi =0 $. In this case, the solution takes the asymptotic expansion
\begin{equation}
\begin{aligned}
f(r)\,=\,\frac37 -\frac{\mu_0}{8\,r^7}\,+\, O(r^{-8}),\label{Soldan}
\end{aligned}
\end{equation}
which approaches (\ref{tre}) at large distance, after rescaling $r\to \hat{r}=\sqrt{7/3}r$, $t\to \hat{t}=\sqrt{3/7}t$. Namely, in coordinates $t$ and $r$ the background metric (\ref{tre}) takes the form
\begin{equation}ds_0^2=-\frac{3}{7}dt^2+\frac{7}{3}dr^2
+r^2\tilde h_{AB}dx^Adx^B,\label{tree}
\end{equation}
where $\tilde h_{AB}dx^Adx^B
=d\Omega_4^2+d\bar {\Omega}_4^2$. This is the background geometry that defines the asymptotia.

\subsection{Gravitational energy}

The solution with $\chi =\xi =0$ has finite gravitational energy, which can be regarded as the physical mass of the solution. A sensible definition of this mass can be obtained either through background subtraction or by using the Brown-York (BY) prescription for gravitational energy, using (\ref{tree}) as a reference background. This yields $E_{\text{BY}} = \int_{\Sigma_8^{\infty}}d^8x
\sqrt{\tilde{h}}r^{8}(K^{(0)}-K)/({8\pi G})$, where $K$ is the trace of the extrinsic curvature, $K^{(0)}$ being that of (\ref{tree}), $\tilde{h}$ is the determinant of the metric on $S^4\times S^4$, and all this integrated on the co-dimension 2 surface $\Sigma^{\infty }_{8}$ defined at $r=\infty $. In the large $r$ limit the leading order of $K$ is $O(r^{-1})$, yielding $K^{(0)}-K\sim \mu_0/r^8$. Collecting all the factors, we obtain
\begin{equation}
E_{\text{BY}}\, =\, \frac{4\pi^3}{9G}\sqrt{\frac{7}{3}}\, \mu_0\label{EBY}
\end{equation}
This result agrees with the standard Newtonian term in the general weak-field expansion in $D$ dimensions
\begin{equation}
g_{tt}(r)\,\simeq \, -k+\frac{16\pi G\, M}{(D-2)\text{Vol}(\Sigma_{D-2})}\frac{1}{r^{D-3}}\, +\, \dots\label{op}
\end{equation}
with $M$ being the physical mass measured with respect to the timelike Killing vector $\partial_t$. $k$ in (\ref{op}) is the relative curvature of the base manifold $\Sigma_{D-2}$; in our case $k={3/7}$. Evaluating for $D=10$ and $\text{Vol}(\Sigma_8)=(8\pi^2/3)^2$, we obtain 
\begin{equation}
M \,=\, \sqrt{\frac{3}{7}}\,E_{\text{BY}}
\end{equation}
which matches (\ref{EBY}), with the factor $\sqrt{{3}/{7}}$ accounting for the relative normalization between the Killing vectors $\partial_t$ and $\partial_{\hat t}$. This provides a consistency check of $E_{\text{BY}}$ as the gravitational energy of the solution.

As a further consistency check, we note that, when $\alpha =\beta =0$, $Q=0$, and the monopole charge vanishes, the definition (\ref{EBY}) satisfies the first law of black hole mechanics $\delta E_{\text{BY}}=T_{\text{H}}\delta S_{\text{BH}}$, with the Hawking temperature and the Bekenstein-Hawking entropy being
\begin{equation}
T_{\text{H}}\,=\, \frac{\sqrt{21}}{4\pi r_H}\ \ , \ \ \ \ \ S_{\text{BH}}\,=\,\frac{16\pi^4r^8_H}{9\,G}
\end{equation}
with the horizon radius $r_H^7=(7/24)\mu_0$. The entropy formula can readily be shown to satisfy the area law, $S_{\text{BH}}={\text{Area}}/(4G)$, using $\text{Vol}(S^4)=8\pi^2/3$ for the volume of the 4-sphere. Of course, this expression is modified when $\alpha > 0 $ or $\beta > 0$. Higher-curvature terms of order $O(R^n)$ give corrections $\Delta S^{(n)}_{\text{BH}}$ to the area law formula, the case of the quadratic and quartic Lovelock corrections being of the form $\Delta S^{(2)}_{\text{BH}}\propto  \alpha \,r^6_H$ and $\Delta S^{(4)}_{\text{BH}}\propto  \beta \,r^2_H$, respectively \cite{Wald, JacobsonMyers}. In the general case, the definition (\ref{EBY}) works.

\section{Conclusions}

We have constructed static solutions representing self-gravitating Yang monopoles in 9 + 1 spacetime dimensions, within a theory of gravity that includes quadratic and quartic curvature terms. We have shown that, if the monopole is situated on a space that is a cone over a non-compact, non-conformally flat Einstein space, a screening effect can render the mass of the solution finite. This is achieved through a precise cancellation between the gravitational backreaction due to the energy concentrated in the monopole field, which is IR-divergent in the absence of higher-curvature corrections, and the purely gravitational effects induced by the quadratic and quartic terms. The key mechanism is that the asymptotic behavior of the higher-curvature contributions depends not only on the energy density but also on the topology and conformal properties of the base manifold. Therefore, by placing the Yang monopole on a cone over a suitably chosen $8$-dimensional surface, it is possible to obtain a self-gravitating solution of finite mass. The same can be achieved in any even number of spacetime dimensions. For example, it is possible to construct Abelian monopoles on a spacetime of 5+1 dimensions that correspond to a cone over the product of two 2-spheres.

Our solution generalizes the backreacting Yang monopoles discussed in \cite{GibbonsTownsend} to a case where the space is not asymptotically maximally symmetric, but rather a cone over a manifold with non-trivial topology. Unlike the asymptotically flat and asymptotically anti-de Sitter self-gravitating non-Abelian monopole solutions of $SO(8)$ YM theory in $D=10$, which are known to have infinite ADM mass, the solution derived here has a finite BY gravitational energy, given by (\ref{EBY}). Our solution can also be regarded as a generalization of the solution reported in \cite{Tekin}, in which Yang monopoles were constructed in quadratic-curvature gravity. It can also be viewed as a charged generalization of some of the solutions with nontrivial base manifolds studied in \cite{Julio, Julio2}.

Although the cancellation of gravitational backreaction effects requires a precise adjustment between the YM coupling constant and the higher-curvature couplings, and might therefore appear to involve fine-tuning, it is noteworthy that this setup admits a solution with the appropriate asymptotic behavior. Naively, one might expect that the effects of quadratic curvature terms, being short-range phenomena, would be unlikely to resolve the problem of IR divergence. As we demonstrate here, this intuition is incorrect; although the quadratic curvature terms decay with distance, their gravitational effects can dominate over the Newtonian term if the underlying manifold is nontrivial. This is precisely what allows the gravitational backreaction due to the monopole energy to be mitigated, and this is precisely the effect we wish to highlight.

\subsection*{Acknowledgments}

G.G. thanks Nicholas Labranche for discussions.


\begin{thebibliography}{100}


\bibitem{Yang}
C.~N.~Yang,
``Generalization of Dirac's Monopole to SU(2) Gauge Fields,''
J. Math. Phys. \textbf{19}, 320 (1978)

\bibitem{GibbonsTownsend}
G.~W.~Gibbons and P.~K.~Townsend,
``Self-gravitating Yang Monopoles in all Dimensions,''
Class. Quant. Grav. \textbf{23}, 4873-4886 (2006)
[arXiv:hep-th/0604024 [hep-th]].

\bibitem{Tchrakian}
T.~Tchrakian,
``Dirac-Yang monopoles and their regular counterparts,''
[arXiv:hep-th/0612249 [hep-th]].

\bibitem{Kihara}
H.~Kihara, Y.~Hosotani and M.~Nitta,
``Generalized monopoles in six-dimensional non-Abelian gauge theory,''
Phys. Rev. D \textbf{71}, 041701 (2005)
[arXiv:hep-th/0408068 [hep-th]].

\bibitem{BPST}
A.~A.~Belavin, A.~M.~Polyakov, A.~S.~Schwartz and Y.~S.~Tyupkin,
``Pseudoparticle Solutions of the Yang-Mills Equations,''
Phys. Lett. B \textbf{59}, 85-87 (1975)

\bibitem{BPST2}
E.~Radu and D.~H.~Tchrakian,
``Static BPS 'monopoles' in all even spacetime dimensions,''
Phys. Rev. D \textbf{71}, 125013 (2005)
[arXiv:hep-th/0502025 [hep-th]].

\bibitem{Hall}
S.~C.~Zhang and J.~p.~Hu,
``A Four-dimensional generalization of the quantum Hall effect,''
Science \textbf{294}, 823 (2001)
[arXiv:cond-mat/0110572 [cond-mat]].

\bibitem{Hall2}
M.~Fabinger,
``Higher dimensional quantum Hall effect in string theory,''
JHEP \textbf{05}, 037 (2002)
[arXiv:hep-th/0201016 [hep-th]].


\bibitem{Hall3}
B.~A.~Bernevig, J.~p.~Hu, N.~Toumbas and S.~C.~Zhang,
``The Eight-dimensional quantum Hall effect and the octonions,''
Phys. Rev. Lett. \textbf{91}, 236803 (2003)
[arXiv:cond-mat/0306045 [cond-mat]].

\bibitem{Polchinski}
J.~Polchinski,
``Open heterotic strings,''
JHEP \textbf{09}, 082 (2006)
[arXiv:hep-th/0510033 [hep-th]].

\bibitem{Bergshoeff}
E.~A.~Bergshoeff, G.~W.~Gibbons and P.~K.~Townsend,
``Open M5-branes,''
Phys. Rev. Lett. \textbf{97}, 231601 (2006)
[arXiv:hep-th/0607193 [hep-th]].


\bibitem{Tekin}
H.~Cebeci, O.~Sarioglu and B.~Tekin,
``Finite mass gravitating Yang monopoles,''
Phys. Rev. D \textbf{78}, 125016 (2008)
[arXiv:0809.0806 [hep-th]].

\bibitem{Lovelock}
D.~Lovelock,
``The Einstein tensor and its generalizations,''
J. Math. Phys. \textbf{12}, 498-501 (1971)

\bibitem{Lanczos}
C.~Lanczos,
``A Remarkable property of the Riemann-Christoffel tensor in four dimensions,''
Annals Math. \textbf{39}, 842-850 (1938)


\bibitem{Zwiebach}
B.~Zwiebach,
``Curvature Squared Terms and String Theories,''
Phys. Lett. B \textbf{156}, 315-317 (1985)


\bibitem{Wheeler}
J.~T.~Wheeler,
``Symmetric Solutions to the Gauss-Bonnet Extended Einstein Equations,''
Nucl. Phys. B \textbf{268}, 737-746 (1986)

\bibitem{Dotti}
G.~Dotti and R.~J.~Gleiser,
``Obstructions on the horizon geometry from string theory corrections to Einstein gravity,''
Phys. Lett. B \textbf{627}, 174-179 (2005)
[arXiv:hep-th/0508118 [hep-th]].

\bibitem{Julio}
G.~Dotti, J.~Oliva and R.~Troncoso,
``Vacuum solutions with nontrivial boundaries for the Einstein-Gauss-Bonnet theory,''
Int. J. Mod. Phys. A \textbf{24}, 1690-1694 (2009)
[arXiv:0809.4378 [hep-th]].

\bibitem{Julio2}
G.~Dotti, J.~Oliva and R.~Troncoso,
``Static solutions with nontrivial boundaries for the Einstein-Gauss-Bonnet theory in vacuum,''
Phys. Rev. D \textbf{82}, 024002 (2010)
[arXiv:1004.5287 [hep-th]].

\bibitem{Charmousis}
C.~Bogdanos, C.~Charmousis, B.~Gouteraux and R.~Zegers,
``Einstein-Gauss-Bonnet metrics: Black holes, black strings and a staticity theorem,''
JHEP \textbf{10}, 037 (2009)
[arXiv:0906.4953 [hep-th]].


\bibitem{Wald}
R.~M.~Wald,
``Black hole entropy is the Noether charge,''
Phys. Rev. D \textbf{48}, no.8, R3427-R3431 (1993)
[arXiv:gr-qc/9307038 [gr-qc]].

\bibitem{JacobsonMyers}
T.~Jacobson, G.~Kang and R.~C.~Myers,
``On black hole entropy,''
Phys. Rev. D \textbf{49}, 6587-6598 (1994)
[arXiv:gr-qc/9312023 [gr-qc]].















\end{thebibliography}
\end{document}